\documentclass[conference]{IEEEtran}
\IEEEoverridecommandlockouts

\usepackage{cite}
\usepackage{amsmath,amssymb,amsfonts}
\usepackage{graphicx}
\usepackage{textcomp}
\usepackage{xcolor}
\usepackage{url}
\usepackage{multirow}
\usepackage{tabularx}
\usepackage{colortbl} 
\usepackage{bigfoot}

\def\BibTeX{{\rm B\kern-.05em{\sc i\kern-.025em b}\kern-.08em
    T\kern-.1667em\lower.7ex\hbox{E}\kern-.125emX}}

\begin{document}

\title{Exploring Text-to-Speech as a Data Source for Speaker Diarization}

\author{
\IEEEauthorblockN{
Sofia Kostandian\textsuperscript{*},
Tatiana Timofeeva\textsuperscript{*},
Ivan Medennikov\textsuperscript{*},\\
Taejin Park,
Nikolay Karpov,
Jagadeesh Balam,
Boris Ginsburg
}
\IEEEauthorblockA{
\textsuperscript{}\textit{NVIDIA, USA}\\
\{skostandian, ttimofeeva, imedennikov\}@nvidia.com \
}
}

\maketitle

\begin{abstract}
Robust speaker diarization training requires large and diverse multi-speaker data, which is often difficult to collect. Synthetic mixtures constructed from real recordings are widely used to mitigate this data scarcity. In this work, we investigate a complementary direction: generating diarization training data with Text-to-Speech (TTS).

We study the impact of TTS-based data generation on end-to-end neural speaker diarization training through three separately evaluated strategies: direct voice cloning from an existing speech corpus, cross-lingual voice cloning for accent diversity, and speech generation using speaker references from a target domain. For each strategy, we create multi-speaker mixtures from real and TTS-generated utterances, applying noise and reverberation augmentations. Our experiments provide a comparative analysis of how different forms of TTS-based augmentation affect speaker diarization performance. Importantly, the proposed augmentation pipeline relies on publicly available speech corpora and open-source or open-weight components, making TTS-based diarization data expansion reproducible and accessible without proprietary data generation tools.
\end{abstract}

\vspace{-1mm}
\section{Introduction}
\vspace{-1mm}
Speaker diarization aims to determine ``who spoke when'' in an audio recording and is a key component of meeting transcription, conversational speech analysis, and multi-talker speech processing. Recent end-to-end neural diarization models have simplified traditional diarization pipelines by directly predicting speaker activities from acoustic features, while also providing a natural way to model overlapping speech \cite{fujita2019endtoend,fujita2019selfattention}. However, the performance of these models strongly depends on the availability of large and diverse multi-speaker training data.

\begingroup
\renewcommand\thefootnote{} %
\footnotetext{* Equal Contribution}
\endgroup

Collecting such data at scale is difficult. Real conversational recordings require speaker activity annotations with accurate timestamps, and obtaining them is expensive, time-consuming, and often constrained by privacy or domain-specific access limitations. This challenge is especially important for meeting-style diarization, where recordings can vary substantially in the number of speakers, speaking style, overlap ratio, room acoustics, microphone configuration, language, and accent. As a result, training only on available real recordings may not provide enough diversity for robust generalization to unseen domains.

Synthetic mixture generation has therefore become a common strategy for training end-to-end diarization systems. Existing simulation pipelines construct multi-speaker recordings by mixing real utterances while controlling speaker turns, silence, overlap, noise, and reverberation. These methods are effective because they provide large amounts of labeled training data without requiring manual diarization annotation. At the same time, they are limited by the recordings used as source material: the generated mixtures can recombine existing speakers and utterances, but they cannot easily introduce new speech content, accents, or target-domain speaker characteristics that are absent from the original corpora.

In this work, we study Text-to-Speech (TTS) as a complementary direction for expanding diarization training data. Modern TTS and voice cloning systems can generate speech from arbitrary text while using reference audio to preserve speaker characteristics. This makes it possible to create synthetic utterances that are not restricted to the original transcriptions and to explore new sources of variation, such as cloned corpus speech, cross-lingual accented speech, and target-domain speaker references. We investigate whether these properties can be useful for end-to-end neural speaker diarization training.

A key aspect of our study is that the data expansion pipeline is built from publicly available speech corpora and open-source or open-weight components. Rather than relying on proprietary TTS services or closed internal datasets, we combine public speech resources, open TTS models, forced alignment, and open multi-speaker simulation tools. This makes the proposed direction practical for reproducible research and for settings where collecting large-scale manually annotated diarization data is difficult.

We evaluate three TTS-based data generation strategies. First, we clone an existing speech corpus and create simulated multi-speaker mixtures in which real and TTS-generated utterances are mixed. Second, we use speaker references from seven Multilingual LibriSpeech (MLS) languages~\cite{pratap2020mls} and Russian LibriSpeech (RuLS)~\cite{ruls} to generate English utterances with cross-lingual voice characteristics, introducing accent diversity into the training data. Third, we generate speech using speaker references from target-domain corpora, aiming to adapt the training distribution toward the evaluation domain. Across these strategies, our goal is to analyze how different forms of TTS-based augmentation affect diarization performance and to identify which types of synthetic speech are most useful for dataset expansion.
The main contributions of this paper are as follows:
\begin{itemize}
    \item We systematically investigate TTS-based speech generation as a scalable data source for training end-to-end speaker diarization models.
    \item We compare three separately evaluated TTS-based strategies: direct corpus voice cloning, cross-lingual accent generation, and target-domain speaker-reference generation.
    \item We analyze the effect of mixing real and TTS-generated utterances under noise and reverberation augmentation for multi-speaker diarization training.
    \item We develop and publicly release a complete open-source TTS-based synthetic data generation pipeline  for speaker diarization.\footnote{https://github.com/NVIDIA-NeMo/Curator}
\end{itemize}
\vspace{-1mm}
\section{Related Work}
\vspace{-1mm}
\subsection{End-to-End Speaker Diarization}
\vspace{-1mm}
Speaker diarization has traditionally been addressed with modular pipelines, including d-vector-based diarization systems such as Wang et al.~\cite{wang2018lstm} and later toolkits that combine speech activity detection, speaker change detection or segmentation, speaker embedding extraction, clustering, and optional resegmentation~\cite{bredin2020pyannote}. Such systems include neural diarization toolkits with separately trained building blocks and advanced clustering approaches such as VBx~\cite{landini2022vbx}. End-to-end neural diarization~(EEND) reformulates the task as a frame-level multi-label prediction problem and directly estimates speaker activity without a separate clustering step. Fujita et al. introduced permutation-free training objectives to address the speaker-label ambiguity in end-to-end diarization \cite{fujita2019endtoend}. Later work replaced recurrent architectures with self-attention blocks, improving the ability of the model to capture long-range speaker and speech-activity dependencies \cite{fujita2019selfattention}.

Several extensions have addressed practical limitations of early EEND systems. EEND with Encoder-Decoder Attractors (EEND-EDA)~\cite{horiguchi2020eendeda} estimates a flexible number of speaker attractors and improves handling of unknown speaker counts. Recent work~\cite{broughton2025pushing} has scaled attractor-based EEND using large-scale synthetic data. EEND with Vector Clustering (EEND-VC)~\cite{kinoshita2020eendvc} combines local end-to-end activity estimation with speaker embedding clustering, making EEND-style models more suitable for long recordings and arbitrary numbers of speakers. DiariZen~\cite{han2025leveraging} further advances the EEND-VC approach by leveraging the WavLM self-supervised speech encoder~\cite{chen2022wavlm}, achieving state-of-the-art performance on multiple benchmarks. Sortformer~\cite{park2025sortformer} resolves the speaker permutation problem using arrival-time ordering and Sort Loss, and its streaming extension introduces a speaker-cache mechanism for online diarization \cite{medennikov2025streaming_sortformer}. The Sortformer family builds on recent efficient speech encoders, including NEST~\cite{huang2025nest} and FastConformer~\cite{rekesh2023fastconformer}.

These advances have increased the importance of training data design. End-to-end diarization models can learn directly from multi-speaker activity labels, but they also require broad coverage of overlap patterns, turn-taking behavior, speaker variability, and acoustic conditions. This has motivated extensive use of simulated multi-speaker data in both early and recent diarization systems.
\vspace{-1mm}
\subsection{Synthetic Data Generation for Diarization}
\vspace{-1mm}
Synthetic mixture generation is widely used to reduce the dependence on manually annotated conversational recordings. In this setting, source utterances are selected from real speech corpora and then combined into multi-speaker mixtures with known speaker activity labels. Simulation frameworks make it possible to control properties such as the number of speakers, silence duration, overlap ratio, reverberation, and background noise.

Several works have studied flexible simulation frameworks for speech and diarization tasks. MMS-MSG~\cite{cordlandwehr2022mmsmsg} provides a modular multi-speaker mixture generator that can create meeting-style mixtures and other multi-speaker scenarios from arbitrary source corpora. Property-aware simulation methods explicitly model mixture statistics such as silence and overlap distributions, enabling the generation of synthetic data with controlled diarization-relevant properties \cite{park2023propertyaware}. Other studies have examined simulated conversations for EEND training \cite{landini2022simulated_conversations}, naturalness of simulated diarization conversations \cite{yamashita2022naturalness}, realistic overlap simulation for multi-talker ASR \cite{yang2023realistic_overlap}, and synthetic conversations for multi-talker ASR \cite{nguyen2024synthetic_conversations}. Finally, the \textit{Mind the Gap} study~\cite{polok2026fastmss} introduces a powerful and efficient FastMSS simulator and further analyzes the impact of synthetic conversational data for multi-talker ASR and speaker diarization, including turn-taking dynamics, source-domain selection, acoustic augmentation, and real/synthetic data mixing. These studies show that synthetic data design has a substantial effect on diarization performance.

However, most diarization simulation methods are based on recombining existing real recordings. This approach is effective and scalable, but the diversity of the generated training data is constrained by the available source corpora. In particular, standard simulation cannot easily introduce new utterance content for a given speaker, generate accented variants, or transfer target-domain speaker characteristics unless such recordings already exist in the training pool.

\begin{figure*}[ht]
\centering
\vspace{-7mm}
\includegraphics[width=0.8\textwidth,keepaspectratio]{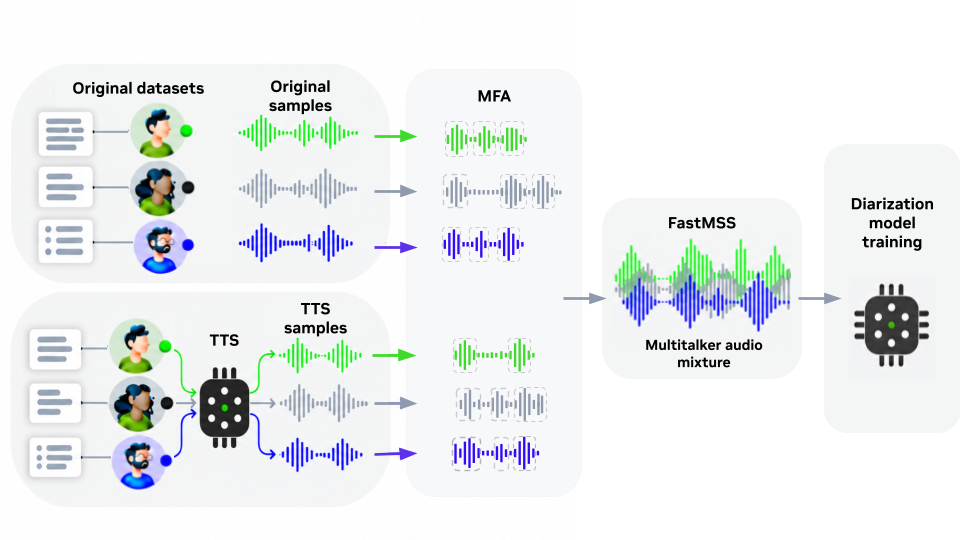}
\vspace{-1mm}

\caption{Overview of the TTS-based data preparation and diarization training pipeline. Text utterances and speaker-reference samples are used to generate synthetic speech with TTS. The generated utterances are aligned with MFA to obtain timing metadata, mixed with real utterances using FastMSS, and used to train the Sortformer diarization model.}
\label{fig:tts-fastmss-pipeline}
\vspace{-3mm}
\end{figure*}
\vspace{-1mm}
\subsection{TTS-Based Data Generation for ASR}
\vspace{-1mm}
TTS-based data augmentation has been studied more extensively in automatic speech recognition (ASR). In ASR, synthetic speech can reduce the dependence on transcribed audio by generating additional utterances from text and adding them to the training data. Prior work has explored the use of synthetic text and TTS-generated speech for ASR data augmentation, showing improvements in low-resource and domain-mismatched settings \cite{laptev2020tts,zevallos2022tts,huang2023text}. More recent work has combined large language models with multi-speaker TTS to generate conversational speech for ASR adaptation \cite{cornell2024generating}. TTS has also been used to improve robustness for accented speech recognition by generating synthetic accented speech from limited reference data \cite{nespoli2024zeroshot}.

These results suggest that TTS can be useful when real annotated speech is scarce or insufficiently diverse. Nevertheless, the requirements of speaker diarization differ from ASR. Diarization training depends not only on speech content and acoustics, but also on speaker identity consistency, speaker separability, turn-taking structure, and overlap patterns. Therefore, it is not obvious whether TTS-generated speech that benefits ASR will also improve diarization training.
\vspace{-1mm}
\subsection{TTS for Speaker Diarization}
\vspace{-1mm}
Compared with ASR, TTS-based data generation for speaker diarization remains underexplored. A systematic analysis of TTS-based voice cloning strategies for expanding end-to-end diarization training data is still missing. In particular, it remains unclear how direct cloning of a source corpus, cross-lingual accent generation, and target-domain speaker-reference generation affect diarization performance when used inside a multi-speaker mixture simulation pipeline.

Our work addresses this gap by evaluating these TTS-based strategies under a common diarization training setup. Rather than treating synthetic speech as a single data source, we separately analyze different ways of generating TTS data and compare their impact on end-to-end neural speaker diarization.
\vspace{-1mm}
\section{Methodology for Data Preparation}
\vspace{-1mm}
This section describes the data preparation pipeline used to convert text utterances and speaker-reference samples into diarization-ready multi-speaker mixtures. The pipeline shown in Figure~\ref{fig:tts-fastmss-pipeline} consists of five stages: preparing TTS job manifests, selecting speaker-reference samples, generating utterance-level speech, producing alignment metadata, and simulating multi-speaker mixtures.

\subsection{Text Utterances}

Each TTS input is represented as one utterance-level job in a JSONL manifest. The manifest stores the utterance identifier, input text, original source audio path, original duration, output audio path, split name, chapter identifier, and speaker-related metadata. The input text provides the linguistic content to be synthesized, while the reference audio path specifies the voice prompt used for zero-shot voice cloning.

This separation makes the text source and the reference-speaker source independent: the same text preparation pipeline can be used with different reference-speaker pools depending on the experiment. After TTS generation, each manifest entry is extended with the generated audio path, generated duration, and the reference audio used by the TTS model. 

\vspace{-1mm}
\subsection{Speaker-Reference Samples}
\vspace{-1mm}
For each synthetic utterance, a reference audio sample is assigned before generation. This reference sample acts as the voice prompt for zero-shot voice cloning and determines the speaker characteristics of the generated utterance. The reference-speaker pool is selected separately for each experimental condition, while the same manifest and generation pipeline is used across all conditions.

The generation stage validates each reference sample before synthesis. In our pipeline, missing references and references shorter than 5 seconds are rejected. This constraint provides the TTS model with sufficient speech for voice prompting and avoids generating utterances from unreliable reference clips.

\vspace{-1mm}
\subsection{Speech Generation}
\vspace{-1mm}
The speech generation stage converts each manifest entry into a single-speaker synthetic utterance. For each entry, the TTS system receives the input text and a reference audio sample, and generates a waveform that speaks the given text using the prompted speaker characteristics. This stage is performed independently for each utterance: there is no conversation-level tracking during TTS generation, and multi-speaker structure is introduced later during mixture simulation.

After generation, the output manifest is updated with the generated audio path, generated duration, and the reference audio used during synthesis. These generated utterances are then passed to the forced-alignment stage to obtain timing metadata for diarization supervision.
\vspace{-1mm}
\subsection{Forced Alignment and Metadata Generation}
\vspace{-1mm}
After TTS generation, we use the Montreal Forced Aligner (MFA) \cite{mcauliffe2017mfa} to align the generated speech with its input text. MFA produces TextGrid files containing word-level timing information. These TextGrid files are then converted into RTTM files for speaker activity supervision and CTM files for word-level timing metadata.

The RTTM conversion treats non-silence word intervals as speech regions for the corresponding speaker. Neighboring speech intervals separated by gaps shorter than 0.2 seconds are merged, while silence markers are ignored. 
Forced-alignment-based labels are crucial in this setting, as framing diarization as a frame-level binary classification demands the strict temporal precision and tight speech boundaries that these labels provide \cite{horiguchi2025repurpose}.
The resulting RTTM and CTM files allow the generated utterances to be used by downstream mixture simulation and diarization training pipelines.
\vspace{-1mm}
\subsection{Multi-speaker Mixture Simulation}
\vspace{-1mm}
The generated utterances and their metadata are used as input to FastMSS\footnote{\url{https://github.com/popcornell/FastMSS}} for multi-speaker simulation. FastMSS creates meeting-style mixtures from single-speaker utterances and supports diarization-oriented outputs such as RTTM files and training manifests. Its turn-taking model samples conversational events such as turn holds, turn switches, interruptions, and backchannels, allowing the simulator to create mixtures with controlled overlap and silence patterns.

In our experiments, FastMSS is used to create mixtures containing real and TTS-generated utterances. Noise and reverberation augmentations are applied during mixture generation. This allows us to evaluate whether TTS-generated data improves diarization training when inserted into the same type of multi-speaker simulation pipeline commonly used for end-to-end diarization.
\vspace{-1mm}
\section{Experimental Setup}
\vspace{-1mm}
The experimental setup, including multi-talker mixture simulation, diarization model training, and evaluation, follows the protocol of \textit{Mind the Gap}~\cite{polok2026fastmss}. All data generation stages are implemented with publicly available resources, including open speech corpora, open TTS models, MFA-based forced alignment, and the FastMSS simulator.
\vspace{-1mm}
\subsection{Mixture Simulation Setup}
\vspace{-1mm}
We generate 90-second training mixtures with up to 4 speakers using the FastMSS simulator. Mixtures are balanced across 1--4 speaker sessions using 1/3/6/10 speaker-count ratio. Augmentations with MUSAN~\cite{musan2015} noises (excluding ``speech'' part) and reverberation with artificial room impulse responses are applied independently for 50\% of mixtures. As a source of data, either real or TTS-generated utterances are used. Notably, the simulator parameters are fixed for all the experiments, to isolate the effect of the TTS-based data source.
\vspace{-1mm}
\subsection{Diarization Model}
\vspace{-1mm}
Following the \textit{Mind the Gap} protocol~\cite{polok2026fastmss}, we train the offline 4-speaker Sortformer~\cite{park2025sortformer} model in the following configuration: initialization with a 109M-parameter NEST~\cite{huang2025nest} encoder, no additional transformer layers, training on randomly sampled 60-second crops. For each experimental condition, we train three models with different random seeds. 
\vspace{-1mm}
\subsection{Evaluation Datasets and Metrics}
\vspace{-1mm}
Evaluation is performed on a multi-domain set of real benchmark datasets: NOTSOFAR-1~\cite{vinnikov2024notsofar}~(NSF1) (3--4 speaker subset, Single-Channel~(SC) and Mix-of-Headset-Microphones~(MHM) conditions), AMI~\cite{mccowan2005ami} (Single Distant Microphone~(SDM) and MHM conditions), AliMeeting~\cite{yu2022m2met,yu2022m2met_summary} (near- and far-field conditions), DIHARD-III evaluation set~\cite{ryant2021dihard} (1--4 speaker subset), and MSDWild~\cite{liu2022msdwild} (the few-talker evaluation split). AMI and AliMeeting are evaluated on 180-second chunks because the full recordings exceed the maximum input length of the offline Sortformer model. For NOTSOFAR-1, AMI and AliMeeting datasets, we use precise ground-truth labels obtained by forced alignment~\cite{horiguchi2025repurpose}, instead of the original segment-level timestamps.

Performance is reported as Diarization Error Rate (DER) with a 0-second collar tolerance. Each reported DER is the average over the three training seeds described above.
\vspace{-1mm}
\subsection{TTS Model Choice}
\vspace{-1mm}
For the main experiments, we use Chatterbox TTS\footnote{\url{https://github.com/resemble-ai/chatterbox}}~\cite{chatterbox2025} in zero-shot voice cloning mode. Each utterance is generated from an input text and a reference speaker waveform. The generation configuration uses a sampling temperature of 0.8 and a classifier-free guidance weight of 0.5. To introduce prosodic variation, we sample the exaggeration parameter uniformly between 0.5 and 1.0 for each utterance. The generated audio is normalized to a target level of -20 dB and written as a 24 kHz WAV file.

We also performed initial experiments with \texttt{Qwen3-TTS-12Hz-1.7B-Base}\footnote{\url{https://huggingface.co/Qwen/Qwen3-TTS-12Hz-1.7B-Base}} model in zero-shot voice cloning mode. The Qwen3-TTS configuration used English generation, \texttt{bfloat16} inference, SDPA attention, x-vector-only voice cloning prompts, a sampling temperature of 0.9, top-$k$ of 50, top-$p$ of 1.0, a repetition penalty of 1.05, and a maximum of 2048 new tokens. Generated audio was normalized to -20 dB and written as WAV files.
\vspace{-1mm}
\section{Experiments and Results}
\vspace{-1mm}
\begin{table*}[ht]
\centering
\caption{\footnotesize Direct LibriSpeech (LS) voice cloning with Chatterbox (CB) TTS and Qwen TTS. DER~(\%) $\downarrow$
  is reported across benchmarks for real LS, TTS-only, and LS+TTS training.}

\label{tab:direct_librispeech_cloning}
\resizebox{0.75\textwidth}{!}{
\begin{tabular}{l cc cc cc c c c }
\hline
\multicolumn{1}{c}{\multirow{2}{*}{Source}} & \multicolumn{2}{c}{NSF1 3-4spk} & \multicolumn{2}{c}{AMI 180s} & \multicolumn{2}{c}{AliMtg 180s} & DH-III & MSD & \multirow{2}{*}{\begin{tabular}[c]{@{}c@{}}Macro \\ AVG\end{tabular}} \\ \cline{2-9}
\multicolumn{1}{ c }{} & MHM & SC & MHM & SDM & Near & Far & 1-4spk & 1-4spk & \\ \hline
LS & 20.7 & 25.9 & 22.0 & 23.9 & 21.5 & 22.9 & 16.3 & 24.3 & $22.2\; {\scriptstyle \pm 0.2}$ \\
CB TTS & 19.3 & 27.4 & 21.5 & 24.7 & 18.6 & 22.5 & 17.2 & 28.6 & $22.5\; {\scriptstyle \pm 0.3}$ \\
Qwen TTS & 18.8 & 27.3 & 22.1 & 26.2 & 18.3 & 22.1 & 18.2 & 28.8 & $22.7\; {\scriptstyle \pm 0.2}$ \\ \hline
LS+CB TTS & 19.3 & 26.2 & 22.6 & 24.8 & 20.5 & 21.9 & 17.0 & 25.4 & $22.2 \; {\scriptstyle\pm 0.1}$ \\
LS+Qwen TTS & 20.0 & 26.4 & 22.4 & 24.6 & 22.0 & 21.9 & 17.5 & 25.5 & $22.6\; {\scriptstyle \pm 0.2}$ \\
LS+Qwen\&CB TTS & 19.4 & 25.3 & 21.9 & 25.0 & 20.3 & 22.7 & 17.0 & 26.1 & $22.2\; {\scriptstyle \pm 0.2}$ \\ \hline

\end{tabular}
}
\vspace{-1mm}
\end{table*}

\begin{table*}[ht!]
\centering
\caption{\footnotesize Cross-lingual voice cloning with Chatterbox (CB) TTS using MLS3 and CL8 reference pools.
  DER~(\%) $\downarrow$ is reported across benchmarks for TTS-only and LibriSpeech (LS)+TTS training with different exaggeration
  ranges.}
\vspace{-1mm}

\label{tab:cross_lingual_reference_cloning}
\resizebox{0.9\textwidth}{!}{
\begin{tabular}{l c cc cc cc c c c}
\hline
\multirow{2}{*}{Source} & \multirow{2}{*}{Reference pool} &
\multicolumn{2}{c}{NSF1 3--4spk} &
\multicolumn{2}{c}{AMI 180s} &
\multicolumn{2}{c}{AliMtg 180s} &
DH-III & MSD &
\multirow{2}{*}{Macro AVG} \\
\cline{3-10}
& & MHM & SC & MHM & SDM & Near & Far & 1--4spk & 1--4spk & \\
\hline
LS & -- & 20.7 & 25.9 & 22.0 & 23.9 & 21.5 & 22.9 & 16.3 & 24.3 & $22.2\; {\scriptstyle \pm 0.2}$ \\
CB TTS (0.5--0.7) & \multirow{2}{*}{MLS3 (404 spk)} & 17.3 & 24.6 & 21.5 & 26.0 & 18.1 & 21.1 & 17.5 & 29.3 & $21.9\; {\scriptstyle \pm 0.2}$ \\
CB TTS (0.8--1.0) & & 18.0 & 25.5 & 20.9 & 25.7 & 17.3 & 20.2 & 17.1 & 26.8 & $21.4 \; {\scriptstyle\pm 0.2}$ \\
\hline
LS+CB TTS (0.5--0.7) & \multirow{3}{*}{MLS3 (404 spk)} & 19.1 & 25.7 & 21.7 & 24.3 & 18.8 & 21.8 & 16.6 & 24.7 & $21.6\; {\scriptstyle \pm 0.1}$ \\
LS+CB TTS (0.8--1.0) & & 17.8 & 25.4 & 20.9 & 24.2 & 18.1 & 20.5 & 16.2 & 25.0 & $21.0\; {\scriptstyle \pm 0.2}$ \\
LS+CB TTS (0.5--1.0) & & 16.5 & 25.8 & 21.4 & 24.1 & 17.8 & 20.1 & 15.9 & 24.7 & $\textbf{20.8}\; {\scriptstyle \pm 0.2}$ \\
LS+CB TTS (0.5--1.0) & CL8 (567 spk) & 18.4 & 25.5 & 22.0 & 24.8 & 17.5 & 20.4 & 16.0 & 26.1 & $21.4\; {\scriptstyle \pm 0.2}$ \\
\hline
\end{tabular}
}
\vspace{-5mm}
\end{table*}
\vspace{-1mm}
\subsection{Experiment 1: Direct LibriSpeech Voice Cloning}
\vspace{-1mm}
In the first experiment, we clone the LibriSpeech corpus~\cite{panayotov2015librispeech} at the utterance level using the same source speakers. The generated utterances preserve the LibriSpeech text structure while replacing the waveform with TTS-generated speech conditioned on reference audio, for TTS here we used the exaggeration rate between 0.5 and 0.7 which provides a conservative augmentation setting. We then use FastMSS to create multi-speaker mixtures in which real and TTS-generated LibriSpeech utterances are mixed. The goal of this experiment is to isolate the effect of TTS as a data augmentation method without changing the speaker pool: the generated data follows the same speaker identities and text distribution as the original LibriSpeech corpus, while only the acoustic realization is replaced by TTS-generated speech.

We first investigate the efficacy of training the model entirely on TTS-generated synthetic data. As shown in Table~\ref{tab:direct_librispeech_cloning}, macro-average DERs of 22.5\% and 22.7\% were achieved by models trained solely on Chatterbox~(CB) TTS and Qwen TTS data, respectively. While these purely synthetic datasets performed comparably to the real acoustic baseline, they did not surpass it. Furthermore, directly augmenting real LibriSpeech data with TTS yielded no synergistic effect. Combining LS with CB TTS, Qwen TTS, or a mixture of both resulted in macro-average DERs hovering between 22.2\% and 22.6\%, indicating no measurable improvement over the baseline.
Given that Qwen3-TTS matched Chatterbox's performance but generated data 2-3 times slower, we selected Chatterbox for all remaining experiments, limiting Qwen3-TTS to this preliminary evaluation.
\vspace{-1mm}
\subsection{Experiment 2: Cross-Lingual Voice Cloning}
\vspace{-1mm}
In the second experiment, we evaluate whether cross-lingual voice cloning can introduce useful accent diversity for speaker diarization training. We generate accented English speech by conditioning the TTS model on non-English speaker references while using text prompts from the English LibriSpeech corpus. To match the average distribution of the English source data, we sample 125 utterances per unique speaker.

We compare two cross-lingual reference pools: \textbf{MLS3} and \textbf{CL8}. MLS3 is a three-language subset of Multilingual LibriSpeech (MLS)~\cite{pratap2020mls} consisting of French, German, and Spanish languages. CL8 expands this to an eight-language pool by adding Dutch, Italian, Polish, and Portuguese from MLS, along with Russian from Russian LibriSpeech (RuLS)~\cite{ruls}. Specifically, the CL8 pool contains 40, 65, 142, 176, 11, 42, 86, and 5 unique speakers for Dutch, Italian, French, German, Polish, Portuguese, Spanish, and Russian, respectively.

The results in Table~\ref{tab:cross_lingual_reference_cloning} demonstrate that controlled accent diversity significantly improves model robustness. The most substantial gains were observed when augmenting the baseline with the three-accent MLS3 pool. Additionally, higher emotional intensity (controlled via the exaggeration rate parameter, indicated in brackets) correlated with better diarization accuracy. The 3-accent CB TTS model with the exaggeration rate between 0.5 and 1.0 achieved the best overall macro-average DER of 20.8\%. Conversely, expanding the dataset to the eight-accent CL8 pool degraded the macro-average DER to 21.4\%. This suggests that introducing a broader set of distinct accents creates synthetic data that is too easily distinguishable from the target distribution, ultimately offering no additional learning benefits to the model.

  \vspace{-2mm}

  \begin{table}[ht]
  \centering
  \caption{\footnotesize AMI speaker-reference generation with Chatterbox TTS. DER~(\%) $\downarrow$ compares LibriSpeech (LS) and LS+TTS
  with/without AMI test-speaker references.}
  \vspace{-1mm}
  \label{tab:ami_adapt}
  \renewcommand{\arraystretch}{1.55}
  \resizebox{0.50\textwidth}{!}{%
  \begin{tabular}{l cc cc cc c c c}
  \hline
  \multirow{2}{*}{Source} & \multicolumn{2}{c}{NSF1 3--4spk} & \multicolumn{2}{c}{AMI 180s} & \multicolumn{2}{c}
  {AliMtg 180s} & DH-III & MSD & \multirow{2}{*}{\begin{tabular}[c]{@{}c@{}}AVG w/o AMI\\DER~(\%) $\downarrow$
  \end{tabular}} \\ \cline{2-9}
   & MHM & SC & MHM & SDM & Near & Far & 1--4spk & 1--4spk & \\ \hline
  LS & 20.7 & 25.9 & 22.0 & 23.9 & 21.5 & 22.9 & 16.3 & 24.3 & $21.9 \; {\scriptstyle\pm 0.3}$ \\ \hline
  +TTS w/o test & 18.3 & 26.0 & 20.1 & 23.1 & 18.3 & 22.0 & 16.5 & 24.3 &
  $\textbf{20.9}\; {\scriptstyle\pm 0.4}$ \\
  +TTS all & 17.8 & 26.3 & 19.9 & 23.4 & 18.6 & 22.1 & 15.4 &
  24.0 & $\textbf{20.7}\; {\scriptstyle \pm 0.2}$ \\ \hline
  \end{tabular}%
  }
  \renewcommand{\arraystretch}{1.0}
  \vspace{-2mm}
  \end{table}

\vspace{-1mm}
\begin{table*}
\centering
\caption{\footnotesize AliMeeting speaker-reference generation with Chatterbox  TTS. DER~(\%) $\downarrow$ is
  reported across benchmarks for LibriSpeech (LS) baseline and LS+TTS training using AliMeeting train/test references and IHM/SDM
  channels.}
\vspace{-1mm}
\label{tab:ali_adapt}
\resizebox{\textwidth}{!}{%
\begin{tabular}{l c c cc cc cc c c c c}
\hline
\multirow{2}{*}{Source} & \multirow{2}{*}{Ref src.} & \multirow{2}{*}{channel}  &
\multicolumn{2}{c}{NSF1 3--4spk} &
\multicolumn{2}{c}{AMI 180s} &
\multicolumn{2}{c}{AliMtg 180s} &
DH-III & MSD &
\multirow{2}{*}{\begin{tabular}[c]{@{}c@{}} AVG \\ w/o AliMtg\end{tabular}} &
\multirow{2}{*}{\begin{tabular}[c]{@{}c@{}} AVG \\ AliMtg \end{tabular}} \\
\cline{4-11}
& & & MHM & SC & MHM & SDM & Near & Far & 1--4spk & 1--4spk & & \\
\hline
LS  & -- & -- & 20.7 & 25.9 & 22.0 & 23.9 & 21.5 & 22.9 & 16.3 & 24.3 & $22.2 \; {\scriptstyle\pm 0.3}$ & $22.2\; {\scriptstyle \pm 0.5}$ \\
\hline
+TTS & test & IHM & 17.3 & 26.3 & 21.4 & 24.1 & 15.8 & 20.4 & 16.6 & 24.3 & $21.7 \; {\scriptstyle\pm 0.2}$ & $18.1\; {\scriptstyle \pm 0.2}$ \\
+TTS & test & SDM & 18.6 & 26.7 & 21.1 & 24.7 & 17.7 & 20.6 & 16.5 & 24.2 & $22.0\; {\scriptstyle \pm 0.3}$ & $19.1\; {\scriptstyle \pm 0.2}$ \\
+TTS & train & IHM  & 17.1 & 26.3 & 20.9 & 24.4 & 15.7 & 20.1 & 16.7 & 24.9 & $21.7\; {\scriptstyle \pm 0.3}$ & $17.9\; {\scriptstyle \pm 0.2}$ \\
+TTS & train & SDM  & 18.8 & 26.5 & 21.4 & 23.9 & 18.1 & 20.9 & 16.1 & 23.7 & $21.7 \; {\scriptstyle\pm 0.3}$ & $19.5\; {\scriptstyle \pm 0.3}$ \\
\hline
+TTS & all & IHM & 16.7 & 27.0 & 21.5 & 24.4 & 16.1 & 20.7 & 16.5 & 24.1 & $21.7\; {\scriptstyle \pm 0.3}$ & $18.4\; {\scriptstyle \pm 0.2}$ \\
\hline
+TTS & all & IHM,SDM & 17.3 & 26.1 & 20.1 & 23.6 & 16.2 & 20.1 & 16.5 & 24.1 & $\textbf{21.3}\; {\scriptstyle \pm 0.3}$ & $\textbf{18.2}\; {\scriptstyle \pm 0.1}$ \\

\hline
\end{tabular}%
}
\vspace{-4mm}
\end{table*}

In our final experiment, we evaluate the impact of matching synthetic training data more closely to the target domain. We extract speaker references from non-overlapping segments of two target-domain corpora: AMI and AliMeeting. For each speaker, we generate 500 utterances using Chatterbox TTS model and random texts from English LibriSpeech. Then we create multi-talker mixtures of these target-domain synthetic utterances. It is important to note that because speaker references originate from the evaluation domain, we experiment with these two setups separately.

Table~\ref{tab:ami_adapt} details our adaptation to the AMI corpus. For this setup as the reference source for TTS generation, we utilized the Individual Headset Microphone~(IHM) recordings under two configurations: one excluding speakers from the test split and another including all 189 AMI speakers. The baseline model trained solely on LibriSpeech achieved a DER of 22.0\% on MHM and 23.9\% on SDM. Augmenting the training set with this AMI-tailored TTS data in both cases yielded a substantial improvement on the headset condition, reducing the MHM DER to 20.1\% and 19.9\% for the test-excluded and all-speaker configurations. Conversely, the impact on the distant channel was minor, with the SDM DER dropping only slightly to 23.1\% and 23.4\%, respectively. Furthermore, the macro-average DER across all other out-of-domain datasets (excluding AMI) improved from 21.9\% to 20.9\% and 20.7\%. This indicates that beyond simply adapting to specific target speakers, the acoustic diversity and channel characteristics introduced by the AMI headset references act as a powerful, general-purpose regularizer that broadly benefits out-of-domain diarization performance.

Next, we explore adaptation to the AliMeeting dataset. This corpus presents a unique challenge for our LibriSpeech-simulated training setup due to a stark language mismatch: the baseline training data is English, while AliMeeting consists of Mandarin Chinese conversations. Unlike the AMI experiment, AliMeeting provides a notably higher number of speakers (60 in test and 452 in train). This scale allows us to investigate the impact of including training and test speakers separately. Furthermore, we experiment with using recordings from both near-filed~(IHM) and distant~(SDM) microphones as the reference audio source. The results for these configurations are presented in Table~\ref{tab:ali_adapt}. From these experiments, we note three key observations. 

First, utilizing IHM speaker references yields a substantial improvement within the target domain, while providing a minor improvement on the out-of-domain average. Notably, the primary performance gains are concentrated in near-field conditions.

Second, the performance gains achieved using only train speakers are remarkably close to those achieved using only test speakers. This similarity strongly suggests that the primary benefit of this TTS augmentation stems from general domain adaptation (capturing the acoustic channel and broad voice characteristics) rather than explicit speaker adaptation.

Third, while SDM is inferior to IHM as a standalone source channel (likely due to reverberation and noise degrading the TTS voice cloning), it remains highly useful in combination. By utilizing comprehensive acoustic mixing that incorporates all distinct profiles (train IHM, train SDM, test IHM, and test SDM), we achieved our most robust generalization. This mixture maintained a strong in-domain average DER of 18.2\% while pushing the out-of-domain macro-average to 21.3\%.

\vspace{-1mm}
\section{Conclusion}
\vspace{-1mm}
In this work, we investigated text-to-speech as a data source for expanding end-to-end speaker diarization training data. We evaluated three TTS-based generation strategies: direct corpus voice cloning, cross-lingual reference-based generation for accent diversity, and target-domain speaker-reference generation. The full pipeline uses publicly available speech corpora and open-source or open-weight components, showing that TTS-based diarization data expansion can be studied without relying on proprietary data generation tools.

Our experiments show that TTS-generated speech can be integrated into multi-speaker simulation pipelines for diarization training, but its impact depends strongly on the generation strategy. Direct corpus cloning provides a controlled way to compare real and synthetic utterances, while cross-lingual reference generation can introduce useful speaker and accent variation. At the same time, while adding more synthetic data can provide some gains, the results suggest that careful selection of data type, diversity, and domain match is more beneficial than simply adding random generated data.

These findings indicate that TTS is a promising but non-trivial augmentation source for speaker diarization. Future work will focus on improving synthetic utterance selection, filtering low-quality generations, studying larger and more diverse reference pools, investigating the synergy between TTS and real multi-talker training data, and better understanding how TTS quality, speaker similarity, and domain matching affect downstream diarization performance.
\vspace{-1mm}

\section*{AI-Generated Content Disclosure}
\vspace{-1mm}

AI-based writing assistance was used for grammar checking, language polishing, and occasional paraphrasing of author-written text. The scientific ideas, experimental design, data generation pipeline, results, analysis, and conclusions were provided and verified by the authors. No AI system was used to generate experimental results.


\vspace{-1mm}

\begin{thebibliography}{00}
\vspace{-1mm}

\bibitem{fujita2019endtoend}
Y. Fujita, N. Kanda, S. Horiguchi, K. Nagamatsu, and S. Watanabe, ``End-to-end neural speaker diarization with permutation-free objectives,'' in \textit{Proc. Interspeech}, 2019.

\bibitem{fujita2019selfattention}
Y. Fujita, N. Kanda, S. Horiguchi, Y. Xue, K. Nagamatsu, and S. Watanabe, ``End-to-end neural speaker diarization with self-attention,'' in \textit{Proc. ASRU}, 2019.

\bibitem{pratap2020mls}
V. Pratap, Q. Xu, A. Sriram, G. Synnaeve, and R. Collobert, ``MLS: A large-scale multilingual dataset for speech research,'' in \textit{Proc. Interspeech}, 2020, pp. 2757--2761.

\bibitem{ruls}
Open Speech and Language Resources, ``Russian LibriSpeech (RuLS),'' SLR96. [Online]. Available: \url{https://www.openslr.org/96/}

\bibitem{wang2018lstm}
Q. Wang, C. Downey, L. Wan, P. A. Mansfield, and I. L. Moreno, ``Speaker diarization with LSTM,'' in \textit{Proc. ICASSP}, 2018.

\bibitem{bredin2020pyannote}
H. Bredin, R. Yin, J. M. Coria, G. Gelly, P. Korshunov, M. Lavechin, D. Fustes, H. Titeux, W. Bouaziz, and M.-P. Gill, ``pyannote.audio: Neural building blocks for speaker diarization,'' in \textit{Proc. ICASSP}, 2020, pp. 7124--7128.

\bibitem{landini2022vbx}
F. Landini, J. Profant, M. Diez, and L. Burget, ``Bayesian HMM clustering of x-vector sequences (VBx) in speaker diarization: Theory, implementation and analysis on standard tasks,'' \textit{Computer Speech \& Language}, vol. 71, 2022.

\bibitem{horiguchi2020eendeda}
S. Horiguchi, Y. Fujita, S. Watanabe, Y. Xue, and P. Garcia, ``End-to-end speaker diarization for an unknown number of speakers with encoder-decoder based attractors,'' arXiv preprint arXiv:2005.09921, 2020.

\bibitem{kinoshita2020eendvc}
K. Kinoshita, M. Delcroix, and N. Tawara, ``Integrating end-to-end neural and clustering-based diarization: Getting the best of both worlds,'' arXiv preprint arXiv:2010.13366, 2020.

\bibitem{han2025leveraging}
M. Han, W. Kang, D. Zelenak, B. Raj, and S. Watanabe, ``Leveraging self-supervised learning for speaker diarization,'' in \textit{Proc. ICASSP}, 2025.

\bibitem{chen2022wavlm}
S. Chen, C. Wang, Z. Chen, Y. Wu, S. Liu, Z. Chen, J. Li, N. Kanda, T. Yoshioka, X. Xiao, J. Wu, L. Zhou, S. Ren, Y. Qian, Y. Qian, J. Wu, M. Zeng, X. Yu, and F. Wei, ``WavLM: Large-scale self-supervised pre-training for full stack speech processing,'' \textit{IEEE Journal of Selected Topics in Signal Processing}, vol. 16, no. 6, pp. 1505--1518, 2022.

\bibitem{broughton2025pushing}
S. J. Broughton and L. Samarakoon, ``Pushing the limits of end-to-end diarization,'' in \textit{Proc. Interspeech}, 2025.

\bibitem{park2025sortformer}
T. Park, I. Medennikov, K. Dhawan, W. Wang, H. Huang, N. R. Koluguri, K. C. Puvvada, J. Balam, and B. Ginsburg, ``Sortformer: A novel approach for permutation-resolved speaker supervision in speech-to-text systems,'' in \textit{Proc. International Conference on Machine Learning (ICML)}, 2025.

\bibitem{medennikov2025streaming_sortformer}
I. Medennikov, T. Park, W. Wang, H. Huang, K. Dhawan, J. Wang, J. Balam, and B. Ginsburg, ``Streaming Sortformer: Speaker cache-based online speaker diarization with arrival-time ordering,'' in \textit{Proc. Interspeech}, 2025, pp. 5238--5242.

\bibitem{huang2025nest}
H. Huang, T. Park, K. Dhawan, I. Medennikov, K. C. Puvvada, N. R. Koluguri, W. Wang, J. Balam, and B. Ginsburg, ``NEST: Self-supervised Fast Conformer as all-purpose seasoning to speech processing tasks,'' in \textit{Proc. ICASSP}, 2025, pp. 1--5.

\bibitem{rekesh2023fastconformer}
D. Rekesh, N. R. Koluguri, S. Kriman, S. Majumdar, V. Noroozi, H. Huang, O. Hrinchuk, K. Puvvada, A. Kumar, J. Balam, and B. Ginsburg, ``Fast Conformer with linearly scalable attention for efficient speech recognition,'' in \textit{Proc. ASRU}, 2023.

\bibitem{cordlandwehr2022mmsmsg}
T. Cord-Landwehr, T. von Neumann, C. Boeddeker, and R. Haeb-Umbach, ``MMS-MSG: A multi-purpose multi-speaker mixture signal generator,'' in \textit{Proc. IWAENC}, 2022.

\bibitem{park2023propertyaware}
T. J. Park, H. Huang, C. Hooper, N. Koluguri, K. Dhawan, A. Jukic, J. Balam, and B. Ginsburg, ``Property-aware multi-speaker data simulation: A probabilistic modelling technique for synthetic data generation,'' in \textit{Proc. CHiME Workshop}, 2023.

\bibitem{landini2022simulated_conversations}
F. Landini, A. Lozano-Diez, M. Diez, and L. Burget, ``From simulated mixtures to simulated conversations as training data for end-to-end neural diarization,'' in \textit{Proc. Interspeech}, 2022, pp. 5095--5099.

\bibitem{yamashita2022naturalness}
N. Yamashita, S. Horiguchi, and T. Homma, ``Improving the naturalness of simulated conversations for end-to-end neural diarization,'' in \textit{Proc. Odyssey}, 2022, pp. 133--140.

\bibitem{yang2023realistic_overlap}
M. Yang, N. Kanda, X. Wang, J. Wu, S. Sivasankaran, Z. Chen, J. Li, and T. Yoshioka, ``Simulating realistic speech overlaps improves multi-talker ASR,'' in \textit{Proc. ICASSP}, 2023, pp. 1--5.

\bibitem{nguyen2024synthetic_conversations}
T.-B. Nguyen and A. Waibel, ``Synthetic conversations improve multi-talker ASR,'' in \textit{Proc. ICASSP}, 2024, pp. 10461--10465.

\bibitem{polok2026fastmss}
A. Polok, I. Medennikov, J. Cernocky, S. Watanabe, L. Burget, and S. Cornell, ``Mind the gap: Impact of synthetic conversational data on multi-talker ASR and speaker diarization,'' arXiv preprint arXiv:2605.15442, 2026.

\bibitem{horiguchi2025repurpose}
S. Horiguchi, N. Tawara, T. Ashihara, A. Ando, and M. Delcroix, ``Can we really repurpose multi-speaker ASR corpus for speaker diarization?'' in \textit{Proc. ASRU}, 2025.

\bibitem{laptev2020tts}
A. Laptev, R. Korostik, A. Svischev, A. Andrusenko, I. Medennikov, and S. Rybin, ``You do not need more data: Improving end-to-end speech recognition by text-to-speech data augmentation,'' arXiv preprint arXiv:2005.07157, 2020.

\bibitem{zevallos2022tts}
R. Zevallos, ``Text-to-speech data augmentation for low resource speech recognition,'' arXiv preprint arXiv:2204.00291, 2022.

\bibitem{huang2023text}
Z. Huang, G. Keren, Z. Jiang, S. Jain, D. Goss-Grubbs, N. Cheng, F. Abtahi, D. Le, D. Zhang, A. D'Avirro, E. Campbell-Taylor, J. Salas, I.-E. Veliche, and X. Chen, ``Text generation with speech synthesis for ASR data augmentation,'' arXiv preprint arXiv:2305.16333, 2023.

\bibitem{cornell2024generating}
S. Cornell, J. Darefsky, Z. Duan, and S. Watanabe, ``Generating data with text-to-speech and large-language models for conversational speech recognition,'' arXiv preprint arXiv:2408.09215, 2024.

\bibitem{nespoli2024zeroshot}
F. Nespoli, D. Barreda, and P. A. Naylor, ``Zero-shot text-to-speech augmentation for automatic speech recognition on low-resource accented speech corpora,'' arXiv preprint arXiv:2409.11107, 2024.


\bibitem{panayotov2015librispeech}
V. Panayotov, G. Chen, D. Povey, and S. Khudanpur, ``LibriSpeech: An ASR corpus based on public domain audio books,'' in \textit{Proc. ICASSP}, 2015, pp. 5206--5210.



\bibitem{mccowan2005ami}
I. McCowan, J. Carletta, W. Kraaij, S. Ashby, S. Bourban, M. Flynn, M. Guillemot, T. Hain, J. Kadlec, V. Karaiskos, M. Kronenthal, G. Lathoud, M. Lincoln, A. Lisowska, W. Post, D. Reidsma, and P. Wellner, ``The AMI meeting corpus,'' in \textit{Proc. International Conference on Methods and Techniques in Behavioral Research}, 2005.

\bibitem{yu2022m2met}
F. Yu, S. Zhang, P. Guo, Y. Fu, Z. Du, S. Zheng, W. Huang, L. Guo, Z. Yan, B. Ma, X. Xu, and H. Bu, ``M2MeT: The ICASSP 2022 multi-channel multi-party meeting transcription challenge,'' in \textit{Proc. ICASSP}, 2022, pp. 6167--6171.

\bibitem{yu2022m2met_summary}
F. Yu, S. Zhang, Y. Fu, L. Xie, S. Zheng, W. Huang, P. Guo, Z. Yan, B. Ma, X. Xu, and H. Bu, ``Summary on the ICASSP 2022 multi-channel multi-party meeting transcription grand challenge,'' in \textit{Proc. ICASSP}, 2022, pp. 9156--9160.
\bibitem{vinnikov2024notsofar}
A. Vinnikov et al., ``NOTSOFAR-1 challenge: New datasets, baseline, and tasks for distant meeting transcription,'' in \textit{Proc. Interspeech}, 2024, pp. 5003--5007.

\bibitem{ryant2021dihard}
N. Ryant et al., ``The third DIHARD diarization challenge,'' in \textit{Proc. Interspeech}, 2021, pp. 3570--3574.

\bibitem{liu2022msdwild}
T. Liu et al., ``MSDWild: Multi-modal speaker diarization dataset in the wild,'' in \textit{Proc. Interspeech}, 2022, pp. 1476--1480.

\bibitem{chatterbox2025}
Resemble AI, ``Chatterbox: Production-grade open source TTS,'' 2025. [Online]. Available: \url{https://github.com/resemble-ai/chatterbox}

\bibitem{mcauliffe2017mfa}
M. McAuliffe, M. Socolof, S. Mihuc, M. Wagner, and M. Sonderegger, ``Montreal Forced Aligner: Trainable text-speech alignment using Kaldi,'' in \textit{Proc. Interspeech}, 2017, pp. 498--502.

\bibitem{musan2015}
D. Snyder, G. Chen, D. Povey, ``MUSAN: A Music, Speech, and Noise Corpus,'' arxiv preprint arXiv:1510.08484v1, 2015.


\end{thebibliography}
\end{document}